\documentclass[11pt]{article}
\usepackage[letterpaper,margin=1in]{geometry}
\usepackage{amsmath,amssymb,booktabs,graphicx,microtype,hyperref}
\usepackage[T1]{fontenc}
\usepackage{lmodern}
\usepackage{placeins}
\hypersetup{hidelinks,pdfcreator={LaTeX}}
\title{Reliability of Copula-Based Missing-Modality Inference under Dependence Shift}
\author{Han Wu\textsuperscript{1}, Yifan Lu\textsuperscript{1}, Chao Deng\textsuperscript{1}, Ming Tian\textsuperscript{2}, Zhang Ping\textsuperscript{2}\\[3pt]
Dai Xu\textsuperscript{2}, Jinping Pao\textsuperscript{2}, Yifan Jin\textsuperscript{2}, Zhong Liu\textsuperscript{2}, Hao Wang\textsuperscript{2}\\[3pt]
{\normalsize \textsuperscript{1}Jinan University, Guangzhou, China}\\[3pt]
{\normalsize \textsuperscript{2}Sun Yat-sen University, Guangzhou, China}}
\date{}
\begin{document}
\maketitle
\begin{abstract}
Probabilistic multimodal inference requires a model of how missing measurements depend on available observations. A fitted conditional distribution may be accurate within a training population yet unreliable when cross-modal associations change. We investigate this issue using a controlled synthetic benchmark with two nonlinearly transformed continuous measurements, a binary response with a latent interaction, and three test-time missingness mechanisms. Across six independent simulation seeds, each with 2,400 complete training observations and 1,600 test observations per correlation setting, we compare marginal and Gaussian-copula conditional point substitution and distributional predictive integration, alongside observed-only and full-information references. Training correlation is 0.75 and test correlations are 0.75, 0.20 and $-0.45$, while both marginal distributions remain unchanged. Under missing completely at random and stable dependence, conditional integration achieves a mean Brier score of 0.1763 versus 0.1998 for marginal integration, with raw-scale median-imputation mean absolute errors of 0.4146 and 0.6025. When the correlation reverses, conditional integration deteriorates to a Brier score of 0.2958, compared with 0.2457 for marginal integration, and nominal 90 \% conditional interval coverage drops to 53.67 \%. The results distinguish feature-level uncertainty from downstream probability quality and show that conditional completion can lose its advantage under dependence shift. These findings motivate missing-subset scoring and interval diagnostics in multimodal research; they are simulation results, not clinical validation.
\end{abstract}
\section{Introduction}
A multimodal decision system typically combines measurements that describe complementary aspects of an underlying state. In clinical informatics, for example, physiological time series provide longitudinal information while radiographs record spatial patterns and reports summarize selected findings. The resulting observations are neither interchangeable nor independent. Their marginal distributions may differ in shape, scale and dimensionality, and the association between them may vary across institutions or acquisition pathways. Multimodal representation learning therefore involves both the representation of individual sources and the relation between sources \cite{baltrusaitis}. When a source is unavailable, these two modeling problems become coupled: the representation used to replace the absent observation is determined by assumptions about the joint distribution, not merely by the range of its values.

The issue is particularly relevant to image--report archives. MedFuse combines clinical time series and radiographs while accounting for examples without paired images \cite{medfuse}. The MIMIC-CXR resource provides an established context for paired imaging and language research \cite{mimic}. A more recent radiographic world-model formulation learns a shared latent state to support diagnostic readout and conditional evidence generation \cite{world}. Such work motivates a distinction between observed evidence and a model-generated estimate of unobserved evidence. Even when a generated representation is compatible with the observed modality, it cannot be presumed to coincide with the particular missing observation. That distinction becomes consequential when the generated representation is used for risk prediction rather than for visual inspection.

A useful probabilistic approach to alignment is to separate the marginal distributions from their dependence structure. Wu et al. develop a variational copula framework for cross-modal learning, using Gaussian mixture marginals and a copula-based objective, and evaluate their model on clinical datasets \cite{cm2}. The present study does not reproduce that architecture or those clinical experiments. Instead, it examines a smaller statistical question that is difficult to isolate in an end-to-end model: what happens to conditional imputation and subsequent prediction when a dependence model estimated in a complete training population is transported to a population where the association has changed? Marginal distributions can remain exactly stable while the cross-modal relation weakens or reverses. In that setting, marginal normalization alone provides little protection against misspecified conditional inference.

Missingness also changes the population on which an imputation procedure is applied. A randomly omitted observation, an observation omitted because of an available measurement, and an observation omitted because of its own unobserved value correspond to distinct mechanisms \cite{rubin,little}. A model can be correctly specified for the unconditional joint law but poorly represent the subset of missing cases when selection depends on the missing value. Thus, an evaluation that averages over all cases may conceal failure precisely where a synthetic representation is needed. For probabilistic downstream decisions, a further distinction is necessary between replacing the absent feature with a point estimate and integrating the predictive distribution over plausible absent features. These alternatives agree only in special circumstances. Nonlinear risk functions make the difference measurable.

The research question is not whether copulas are universally advantageous, but how the apparent advantage depends on transportability of the fitted conditional distribution. This motivates a controlled factorial simulation with two transformed continuous measurements, a nonlinear binary response model, and a single missing block. The underlying dependence is known in the simulator and is varied independently of the marginal transforms. Training uses complete synthetic samples; test missingness is imposed under random, observed-dependent and hidden-value-dependent selection. The same fitted risk classifier is reused for all completion strategies so that differences can be attributed to the completion or integration rule rather than an unrelated classifier architecture. An observed-only classifier and a full-information comparator establish two useful operating references.

Three contributions follow from this design. First, it separates changes in dependence from changes in feature scale and evaluates the fitted conditional distribution directly, through point error and interval coverage. Second, it compares point substitution with deterministic integration of a nonlinear probability function, evaluating proper predictive losses on the missing subset rather than relying solely on discrimination. Third, it identifies settings in which a simple marginal reference can be preferable to a more informative but misspecified conditional model. The work is a synthetic methodological evaluation, not a clinical risk model or a claim about the performance of CM$^2$ on patient data.

\section{Related Work}
\subsection{Multimodal representation and alignment}
The taxonomy of multimodal learning distinguishes representation, alignment, fusion, translation and co-learning \cite{baltrusaitis}. These problems overlap, but it is useful to distinguish a fusion function that combines present inputs from a probabilistic model that specifies how an absent input relates to a present one. Feature concatenation can support rich predictions when a sufficiently expressive classifier is trained on paired data, yet it does not by itself specify a distribution over unavailable features. Conversely, a well-fitted joint distribution is not sufficient for a useful predictive model unless the task-specific information is retained. MedFuse provides an example of the clinical relevance of learning from paired and unpaired observations \cite{medfuse}. CM$^2$ explicitly models cross-modal structure via a copula objective and mixture-based marginal representations \cite{cm2}. Both works consider richer modalities than the two scalar observations studied here. The objective of reducing the present model to two continuous measurements is experimental identifiability: the direction and magnitude of latent association can be changed while the univariate distributions remain fixed.

Spatial grounding provides a related but distinct instance of alignment. Xi et al. describe a findings-conditioned segmentation method that connects clinical language and chest radiographic regions \cite{grounding}. In this setting, coherent alignment must retain the spatial evidence relevant to a finding, rather than only produce a plausible report or plausible image. Their work addresses an actual image--language segmentation task. We use it as motivation for evaluating what a representation retains when information is missing; no segmentation network or chest radiograph is used in the simulation. Similarly, the radiographic world model in \cite{world} concerns learned state and conditional generation. It should not be interpreted as a direct statistical baseline for the present two-variable experiment.

\subsection{Copulas and conditional prediction}
Sklar's theorem relates a multivariate distribution to its univariate marginals and a copula \cite{sklar}. For continuous random variables, the copula is unique for the specified joint distribution. This property does not imply that a parametric copula estimated on one population is valid on another. The Gaussian copula is a convenient special case in which rank-based transformations map continuous observations to approximately normal scores and dependence is represented by a correlation matrix. In the bivariate case, the conditional distribution has an elementary form, allowing the contribution of dependence estimation to be analyzed without stochastic training of an encoder. Zhao and Udell develop Gaussian-copula imputation for mixed data, including incomplete observations \cite{zhao}. Their subsequent uncertainty-aware low-rank model addresses high-dimensional matrix completion \cite{zhao2}. These works are more general than the present implementation, which estimates a complete-data bivariate copula using empirical distributions and a sample correlation. We do not claim a new copula estimator.

Conditional completion differs fundamentally from drawing a replacement from the marginal distribution. A marginal draw can retain the overall range of a missing feature while losing its case-specific association with available measurements. Conditional completion exploits that association, but the benefit depends on the correctness of the assumed conditional law. A narrower conditional interval is desirable only if it retains the intended coverage. A dependence shift can leave both empirical marginals unchanged while moving the conditional center and changing the residual variance. This provides an explicit reason to evaluate marginal and conditional methods under identical univariate distributions, rather than allowing differences in scales and preprocessing to confound the comparison.

\subsection{Missingness and selection}
Rubin's framework distinguishes missing completely at random, missing at random and missing not at random according to the information on which the missingness mechanism depends \cite{rubin}. Little discusses qualifications to the interpretation of these assumptions and their relationship to likelihood-based inference \cite{little}. The mechanism matters here because the conditional distribution relevant to a missing case is not necessarily the same as the unconditional distribution estimated from complete training observations. If missingness is determined by an observed feature alone, a correctly specified distribution conditional on that feature remains applicable. If selection depends on the unobserved value even after conditioning on the observed feature, the distribution of missing values is tilted. A model that ignores this tilt can produce systematically biased completions. Missingness in a real clinical dataset can depend on ordering practices, scheduling and acquisition constraints; a random masking exercise cannot demonstrate robustness to all of those mechanisms. We consequently separate the mechanisms in the simulator and report the realized missing fraction.

\subsection{Predictive uncertainty and scoring}
Probability quality is distinct from the ranking measured by the area under the receiver operating characteristic curve (AUROC). Calibration research highlights the need to assess the correspondence between predicted confidence and empirical outcomes \cite{guo}. A model can rank observations correctly while assigning inappropriate probabilities. The Brier score and logarithmic score provide complementary views of probability error \cite{brier,gneiting}; the latter is particularly sensitive to assigning low probability to an observed outcome. For a nonlinear classifier, using the probability at the expected latent feature does not generally equal averaging the probabilities over the feature distribution. Integrating over a conditional distribution can therefore change predictive loss while leaving ordering largely unchanged. The present experiment treats predictive integration as a deterministic quadrature problem. Its purpose is to measure the consequences of distribution choice, not to demonstrate a novel calibration algorithm or estimate uncertainty in the fitted parameters.

\section{Methods}
\subsection{Synthetic population and outcome}
Let $A,E$ be independent standard normal variables and set $B=\rho A+\sqrt{1-\rho^2}E$. Observable measurements are $X=\sinh(0.8A)$ and $Y=\exp(0.65B)$. Both transformations are strictly increasing; their marginal distributions are invariant to $\rho$. The synthetic binary label $D$ is generated by
\begin{equation}
 D\mid A,B\sim\operatorname{Bernoulli}\left[\sigma(-0.15+0.8A+1.3B+0.55AB)\right],
\end{equation}
where $\sigma(t)=(1+e^{-t})^{-1}$. The coefficients are simulator choices, not estimates of clinical effects. The interaction ensures that the contribution of the second feature to risk can depend on the first feature. For each of six independent simulation seeds (501--506), 2,400 complete training examples are drawn at $\rho=0.75$. Independently generated test sets of 1,600 examples are drawn at each of $\rho\in\{0.75,0.20,-0.45\}$. No test examples are used to fit the classifier, marginal transforms or correlation. The same test set is reused across the three missingness mechanisms at a given seed and correlation, allowing paired descriptive comparisons.

\subsection{Empirical normal scores and classifier}
For a sorted training feature $s_1,\ldots,s_n$, we use the rank-based transform
\begin{equation}
 T_s(v)=\Phi^{-1}\left(\frac{\#\{s_i\leq v\}+0.5}{n+1}\right),
\end{equation}
with the probability clipped to $[10^{-5},1-10^{-5}]$. The inverse transform for imputation is a linearly interpolated empirical quantile, $Q_s(\Phi(z))$. The estimated training correlation $\hat r$ is the Pearson correlation of transformed training scores. A logistic classifier $f(a,b)=\sigma(\theta_0+\theta_1a+\theta_2b+\theta_3ab)$ is fitted with scikit-learn, using inverse regularization strength 10 and a 500-iteration limit. A separate logistic classifier of the observed score $a$ alone is fitted on the same complete training set. In the missingness experiment, the full-information classifier is used for cases with both features available. On missing cases, only the first feature and the chosen inference rule determine the prediction. The full-information comparator uses the withheld value for evaluation only and is not a deployable method for missing cases.

\subsection{Missing block mechanisms}
The first measurement is always present. For the second, draw $U\sim\operatorname{Uniform}(0,1)$ independently of the latent variables and define $M=\mathbf{1}\{U<\sigma(\gamma+v)\}$, where $M=1$ denotes missingness. The driver $v$ is $0$, $1.35A$ or $1.35B$ for MCAR, MAR and MNAR, respectively. The intercept $\gamma$ is selected by bisection in the simulator to give a mean missingness probability of 0.4 on the generated test cohort. This use of latent test values is solely part of the data-generating mechanism, not information supplied to a predictor. The same uniforms are reused across mechanisms within a cohort. Realized missing fractions fluctuate around the target. All methods are evaluated on identical missing cases within a condition.

\subsection{Completion and predictive integration}
The fitted copula implies $\widehat B\mid a\sim N(\hat r a,1-\hat r^2)$. The marginal reference is $N(0,1)$. For a selected distribution with mean $\mu$ and standard deviation $s$, point substitution evaluates $f(a,\mu)$. Distributional integration evaluates
\begin{equation}
 p(a)=\int f(a,b)\,\varphi(b;\mu,s^2)\,db
 \approx \frac{1}{\sqrt\pi}\sum_{k=1}^{24} w_k f(a,\mu+\sqrt{2}s t_k),
\end{equation}
where $t_k,w_k$ are Gauss--Hermite quadrature nodes and weights before normalization. This gives four combinations: marginal point, marginal integration, conditional point and conditional integration. The same classifier coefficients are used across them. For feature reconstruction, the empirical inverse at $\mu$ is a median estimate in the observation scale, not generally the raw-scale conditional mean. A nominal 90\% interval is obtained by transforming $\mu\pm 1.644854s$ back to that scale. Point and integration methods with the same completion distribution have the same feature-level interval; these metrics are not independent replications.

\subsection{Evaluation and aggregation}
For the missing subset $\mathcal M$, Brier score and negative log likelihood are
\begin{align}
 \mathrm{BS}&=|\mathcal M|^{-1}\sum_{i\in\mathcal M}(p_i-D_i)^2,\\
 \mathrm{NLL}&=-|\mathcal M|^{-1}\sum_{i\in\mathcal M}[D_i\log p_i+(1-D_i)\log(1-p_i)].
\end{align}
We also compute AUROC, raw-scale median-imputation mean absolute error, empirical interval coverage and mean interval width. Overall Brier score, which combines the full-information prediction on present cases and the selected completion strategy on missing cases, is retained in the data file. Means are calculated across six equally weighted seed-level results. Standard deviations in the figure describe variation across seeds, not confidence intervals or clinical sampling uncertainty. The experiment was not preregistered. The design is intended to reveal sensitivity in a known simulator; it is not a statistical claim about an external patient population.

\section{Results}
\begin{table}[htbp]\centering\small
\caption{Missing-subset predictive scores under MCAR (six-seed means). Lower Brier and NLL are better.}\label{tab:brier}
\begin{tabular}{lrrr}\toprule
Test correlation / method & Brier & AUROC & NLL \\
\midrule
0.75: Marginal point & 0.1897 & 0.8114 & 0.5647 \\
0.75: Marginal integration & 0.1998 & 0.8114 & 0.5882 \\
0.75: Conditional point & 0.1766 & 0.8114 & 0.5291 \\
0.75: Conditional integration & 0.1763 & 0.8114 & 0.5272 \\
0.75: Observed only & 0.1775 & 0.8114 & 0.5328 \\
0.75: Full information & 0.1583 & 0.8453 & 0.4817 \\
0.20: Marginal point & 0.2187 & 0.7061 & 0.6274 \\
0.20: Marginal integration & 0.2205 & 0.7061 & 0.6312 \\
0.20: Conditional point & 0.2335 & 0.7058 & 0.7082 \\
0.20: Conditional integration & 0.2281 & 0.7058 & 0.6719 \\
0.20: Observed only & 0.2261 & 0.7061 & 0.6575 \\
0.20: Full information & 0.1645 & 0.8337 & 0.4988 \\
-0.45: Marginal point & 0.2557 & 0.5630 & 0.7081 \\
-0.45: Marginal integration & 0.2457 & 0.5630 & 0.6833 \\
-0.45: Conditional point & 0.3078 & 0.5625 & 0.9591 \\
-0.45: Conditional integration & 0.2958 & 0.5625 & 0.8721 \\
-0.45: Observed only & 0.2907 & 0.5630 & 0.8266 \\
-0.45: Full information & 0.1836 & 0.7862 & 0.5452 \\
\bottomrule\end{tabular}\end{table}
\begin{table}[htbp]\centering\small
\caption{Feature reconstruction under MCAR: mean absolute error of the median imputation, coverage and mean width of nominal 90 percent intervals.}\label{tab:imp}
\begin{tabular}{lrrr}\toprule
Correlation / law & MAE & Coverage (\%) & Width \\
\midrule
0.75: Marginal & 0.6025 & 90.37 & 2.5748 \\
0.75: Conditional & 0.4146 & 90.13 & 1.7425 \\
0.20: Marginal & 0.6094 & 90.47 & 2.5748 \\
0.20: Conditional & 0.6881 & 65.96 & 1.7389 \\
-0.45: Marginal & 0.5949 & 90.47 & 2.5748 \\
-0.45: Conditional & 0.8833 & 53.67 & 1.7311 \\
\bottomrule\end{tabular}\end{table}
\begin{table}[htbp]\centering\small
\caption{Selection mechanisms and dependence shift. CI and MI denote conditional and marginal integration; coverage refers to the conditional feature interval.}\label{tab:mech}
\begin{tabular}{lrrrr}\toprule
Correlation / mechanism & Missing fraction & CI Brier & MI Brier & Coverage (\%) \\
\midrule
0.75: MCAR & 0.399 & 0.1763 & 0.1998 & 90.13 \\
0.75: MAR & 0.400 & 0.1625 & 0.2013 & 90.33 \\
0.75: MNAR & 0.405 & 0.1615 & 0.2019 & 89.76 \\
0.20: MCAR & 0.401 & 0.2281 & 0.2205 & 65.96 \\
0.20: MAR & 0.400 & 0.2436 & 0.2282 & 65.38 \\
0.20: MNAR & 0.403 & 0.2133 & 0.2223 & 64.89 \\
-0.45: MCAR & 0.402 & 0.2958 & 0.2457 & 53.67 \\
-0.45: MAR & 0.400 & 0.3505 & 0.2650 & 51.96 \\
-0.45: MNAR & 0.404 & 0.2599 & 0.2396 & 50.85 \\
\bottomrule\end{tabular}\end{table}

\subsection{Stable and shifted dependence}
Table~\ref{tab:brier} reports predictive performance on the missing subset under MCAR. When the test correlation equals the training correlation, conditional integration reduces mean Brier score from 0.1998 to 0.1763 relative to marginal integration. The observed-only model achieves 0.1775 and the conditional point method achieves 0.1766. The gain from explicitly integrating the conditional law is therefore small in this setting compared with the gain from using the appropriate dependence model. The full-information comparator performs best among the listed methods at the reference correlation, reflecting the value of the actual second measurement. When the correlation decreases to 0.20, conditional integration has a higher mean Brier score than marginal integration. Under negative correlation the discrepancy is larger. The AUROC values in Table~\ref{tab:brier} indicate that the risk ranking for the different missing-feature rules is very similar, despite appreciable differences in probability error. This is consistent with each rule depending on a single available score and demonstrates why AUROC alone is insufficient for this experiment.

\begin{figure}[htbp]\centering\includegraphics[width=\linewidth]{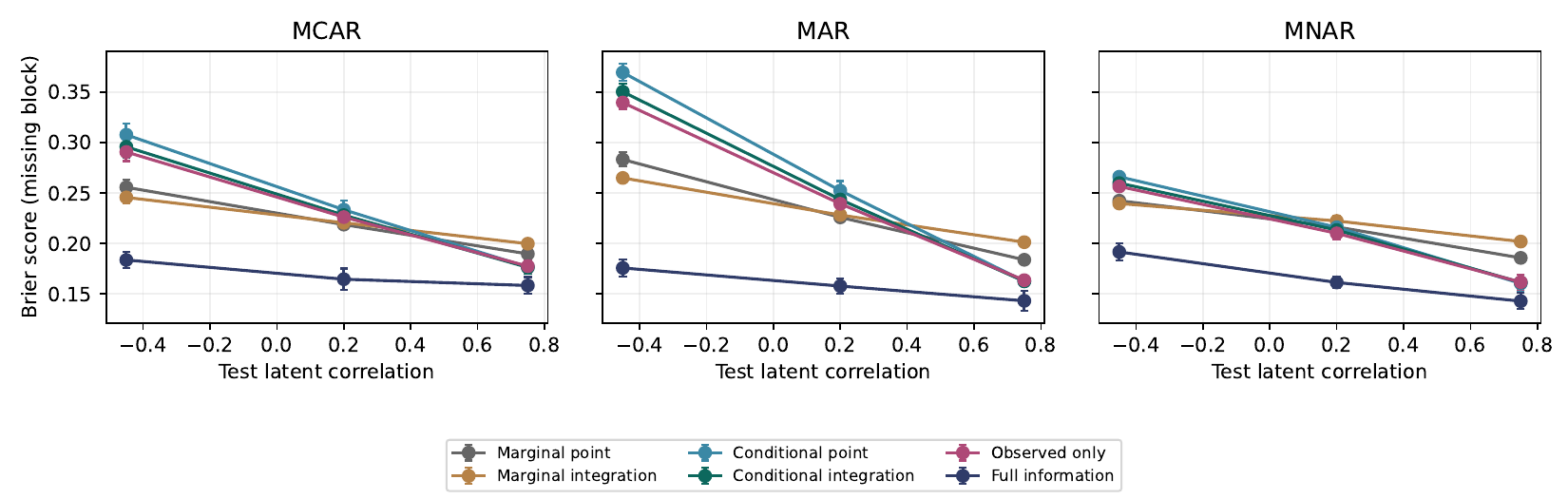}\caption{Brier score on the missing subset. Points and error bars are means and sample standard deviations across six simulation seeds. Each panel represents a different test selection mechanism.}\label{fig:brier}\end{figure}
\subsection{Feature completion and interval reliability}
Table~\ref{tab:imp} shows the empirical performance of the two completion distributions. At the reference correlation under MCAR, the conditional median has smaller raw-scale error (0.4146 versus 0.6025) and a narrower interval than the marginal alternative, with coverage close to the nominal 90\%. At correlation $-0.45$, the conditional interval covers only 53.67\% of withheld measurements, while the marginal interval covers 90.47\%. Thus, the precision of the conditional distribution becomes misleading when the correlation model is transported into an incompatible population. This is a direct failure of feature-level uncertainty, independent of the chosen risk loss. Marginal completion is not a universally accurate solution: it discards predictive association and can be biased on selected subsets. Nevertheless, in this constructed setting it is a useful stable reference because the univariate laws do not change.
\begin{figure}[htbp]\centering\includegraphics[width=.94\linewidth]{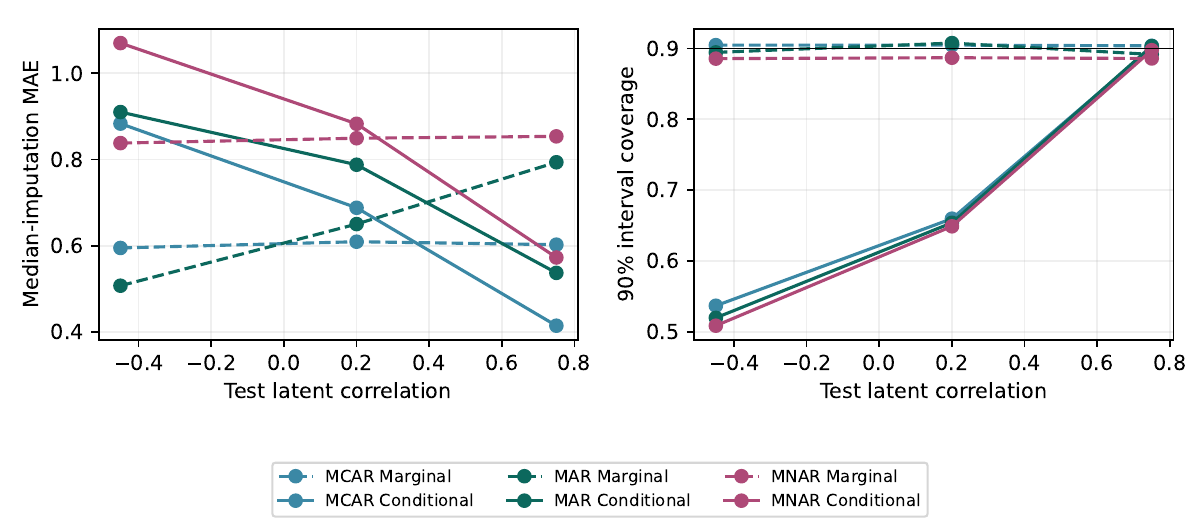}\caption{Median-imputation mean absolute error and empirical interval coverage. Solid lines are conditional completion and dashed lines are marginal completion.}\label{fig:imp}\end{figure}

\subsection{Dependence and missingness interact}
\begin{figure}[htbp]\centering\includegraphics[width=.92\linewidth]{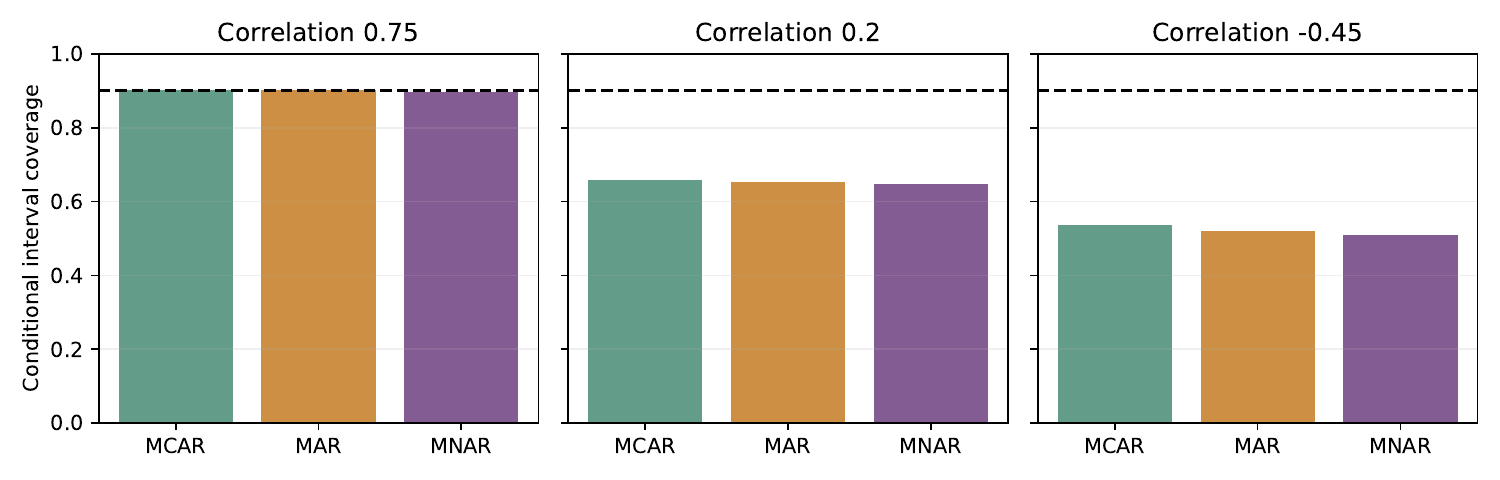}\caption{Empirical conditional interval coverage by mechanism and test correlation. The dashed line marks the nominal 90\% target.}\label{fig:cov}\end{figure}

Table~\ref{tab:mech} and Figure~\ref{fig:brier} separate observed-dependent and hidden-value-dependent selection. The missing subset is selected differently under each mechanism, and absolute Brier scores across mechanisms should not be interpreted as paired improvements on the same examples. Within each mechanism, however, the methods share the same masked cases. At negative test correlation, conditional integration is less effective than marginal integration for all three mechanisms. Conditional interval coverage is close to 90\% in the reference setting but deteriorates with dependence shift across the three mechanisms (Figure~\ref{fig:cov}). The reference MNAR coverage is close to nominal in this particular simulation; it would be incorrect to infer that MNAR can generally be ignored. The extent of the selection tilt depends on the driver, association strength, missing fraction and chosen interval. The present result is an observation about one generator, not a guarantee about nonignorable missingness.

\FloatBarrier
\section{Discussion}
The main finding is that retaining the marginal distributions is not sufficient for transporting a conditional completion model. The conditional approach benefits from the known positive association in the reference population, producing a more concentrated and more accurate estimate of the missing observation. When the association weakens or reverses, that concentration can instead create false confidence. In the negative-correlation setting, the fitted conditional center moves in the wrong direction for many observed values, and the residual variance estimated under strong positive association is too restrictive. The observed degradation in feature coverage is therefore a natural consequence of misspecification, rather than evidence that a particular optimizer or neural representation failed.

The results also distinguish two meanings of uncertainty. One concerns the unobserved feature: how broad is the range of values compatible with the observed feature? The other concerns the predicted event probability after averaging over that range. Integrating a nonlinear classifier changes probability estimates, but it does not repair an incorrect feature distribution. The comparison between conditional point and conditional integration is intentionally controlled: both use the same transformed conditional law and the same fitted risk function. Any difference in predictive scores is attributable to evaluating the function at a point versus averaging over a distribution. This difference is modest at the stable reference correlation, while the choice of conditional or marginal law becomes more consequential under shift.

For multimodal evidence generation, the lesson is not to replace modern conditional models with a univariate marginal in every application. Rich image and language representations may include multiple independent cues that enable better transport. The relevant evaluation should nevertheless ask whether predicted uncertainty remains reliable in the target acquisition context and whether generated evidence supports decisions without overstating what was observed. A clinically useful validation could compare missing-case prediction against an observed-only alternative, assess calibration on held-out institutions, and report uncertainty separately for naturally missing and artificially masked observations. Such an evaluation would require genuine paired clinical data and appropriate access and governance.

The use of proper scores also suggests that a successful ranking comparison cannot establish reliable probability estimates. In the present design each missing-case prediction is a function of a single observation, so several methods induce nearly the same ordering. The probability mappings can still differ substantially. If a decision threshold is used, differences in probability calibration may translate into different selection rates even at similar AUROC. No threshold policy or clinical utility was evaluated here. The full-information reference is useful for interpreting how much information is absent, but it is not an achievable upper bound for every finite-sample risk metric because the classifier itself is estimated.

The simulation provides a controlled baseline for more complex studies of missing-modality models. It does not establish that a dependence shift of the chosen magnitude occurs in any particular hospital. Nor does it provide evidence for a specific adaptation strategy. Methods that estimate target dependence from a small paired subset, allow broader predictive distributions, or explicitly model missingness could be evaluated in future work. The present results show why such comparisons should include uncertainty coverage as well as downstream prediction and should retain simple reference procedures.

\section{Limitations}
Only two continuous measurements are modeled, with Gaussian latent dependence and monotone transformations. The response is synthetic, and no real clinical outcome or image is analyzed. Training is fully observed, so the study does not evaluate parameter estimation from incomplete training data. The distributional changes are intentionally limited to dependence and selection; marginal drift, high-dimensional features, temporal structure, and label mechanism shift are absent. The empirical CDF is estimated from a finite training set and clips extreme scores, which can affect tail predictions. The nominal interval concerns the missing feature conditional on the fitted model and does not incorporate parameter uncertainty. The six seeds are simulation replicates, not independent clinical sites. Reported differences are descriptive; no superiority hypothesis is tested. No comparison with the implementation of CM$^2$, MedDream or CF2Seg has been performed.

\section{Analytical Interpretation and Supplementary Results}
\subsection{An exact reference for coverage under correlation shift}
A useful property of the simulator is that a substantial part of the behavior can be derived without fitting a classifier. Suppose that the marginal transforms and training correlation $r$ are known exactly, and that selection is independent of both latent variables. Under the target correlation $\rho$, the residual relative to the source conditional predictor is
\begin{equation}
 B-rA=(\rho-r)A+\sqrt{1-\rho^2}E.
\end{equation}
Independence of $A$ and $E$ implies a residual variance $v_\rho=1+r^2-2r\rho$. The fitted source interval, in latent coordinates, has half-width $z_{0.95}\sqrt{1-r^2}$. Its target population coverage is consequently
\begin{equation}
 c(\rho;r)=2\Phi\left(z_{0.95}\sqrt{\frac{1-r^2}{1+r^2-2r\rho}}\right)-1.
\end{equation}
This expression is valid for the ideal population model under MCAR. Because the observation transform is strictly increasing, the event that the true feature lies between transformed bounds is equivalent to the latent coverage event. In the implemented experiment, empirical marginal transforms and finite-sample correlation estimates perturb this ideal expression. The comparison is nevertheless informative because the theoretical coverage deterioration is driven by the joint distribution alone. In particular, a reduction in correlation increases the residual variance relative to the interval width fixed during training. Marginal intervals do not exploit the observed measurement, but their nominal coverage is unchanged under MCAR when the target marginal is unchanged. Their coverage is not generally invariant under outcome-dependent or feature-dependent selection.

The conditional mean error also has a transparent form. Under the true latent model, the conditional predictor $rA$ has squared error expectation $1+r^2-2r\rho$, whereas the marginal predictor zero has squared error expectation one. For positive $r$, the conditional predictor improves latent mean squared error only when $\rho>r/2$. For the specified source value $r=0.75$, this boundary is 0.375, between the reference and weakened-dependence test settings. It is not a threshold for raw-scale MAE or downstream Brier score: the exponential observation transform and nonlinear risk function prevent those quantities from following the same simple expression. The derivation explains why a particular source estimate can be worse than ignoring dependence without claiming that the same numerical boundary applies to clinical data.

\subsection{Paired seed comparisons and aggregate scores}
The original scores emphasize observations with a withheld second feature. To clarify the impact of this choice, Table~\ref{tab:paired} uses the saved seed-level metrics to compare conditional and marginal integration directly and records the number of seeds favoring the conditional method. The table also reports the difference on the full test cohort. Both procedures use identical full-information predictions whenever the second feature is present. If $m$ denotes the realized missing fraction, the overall Brier difference within each seed is therefore exactly $m$ times the missing-subset difference. An aggregate score can dilute a failure that is concentrated among unavailable observations. Conversely, a large missing-subset difference may contribute only moderately to the population mean when missingness is rare. A comparison of methods should specify which estimand is relevant rather than treating the two denominators as interchangeable.

\begin{table}[htbp]\centering\small
\caption{Post hoc paired seed differences in Brier score (conditional minus marginal integration) and idealized latent interval coverage under MCAR. Negative differences favor conditional integration. SD describes six seed replicates.}\label{tab:paired}
\begin{tabular}{rrrrrr}\toprule
$\rho$ & Missing $\Delta$ & SD & Seeds $\Delta<0$ & Overall $\Delta$ & Ideal cov. (\%) \\
\midrule
0.75 & -0.0235 & 0.0046 & 6/6 & -0.0094 & 90.00 \\
0.2 & 0.0076 & 0.0047 & 0/6 & 0.0031 & 66.71 \\
-0.45 & 0.0502 & 0.0054 & 0/6 & 0.0202 & 53.30 \\
\bottomrule\end{tabular}\end{table}

The ideal coverage in the final column is evaluated at the exact training correlation of 0.75 and is not fitted to the empirical outcomes. The correspondence with Table~\ref{tab:imp} supports the interpretation that the observed undercoverage arises from a misspecified conditional law. Residual disagreement is expected because the finite-sample transforms, estimated correlations and realized masks are not identical to the population assumptions. The paired score variation is descriptive; the seed count is not interpreted as a hypothesis test. This supplementary analysis was derived after the main simulation and does not constitute an independent replication.

\subsection{Implications for transport and validation design}
A model can be well calibrated in its development setting and degrade under distribution shift, as demonstrated in broader predictive uncertainty benchmarks \cite{ovadia}. In this experiment, the source and target have equal one-dimensional marginal laws; inspection of either feature distribution alone cannot diagnose the changed association. Even a sample of the available measurement from missing cases cannot identify an unrestricted target dependence structure. A paired target subset can provide information on that structure, but its selection mechanism must be understood. If the paired cases are not representative of the missing cases, a direct estimate of dependence may describe a selected rather than the intended population.

Weighted conformal prediction addresses certain covariate-shift problems when the relevant likelihood ratio is known or estimable \cite{tibshirani}. That result does not automatically apply here: the conditional law of the withheld variable given the observed variable changes, and the MNAR mechanism may alter it further. A future validation protocol could collect a deliberately paired target subset, evaluate a predeclared adaptation rule on a separate subset, and distinguish coverage for missing and complete cases. Without such data, sensitivity bounds or explicit alternative dependence assumptions are more defensible than asserting transported calibration. These are methodological implications of the simulator, not evaluated adaptation algorithms.

\section{Conclusion}
This study examines the sensitivity of copula-based missing-feature completion to a change in latent dependence. In a controlled synthetic benchmark, conditional completion improves median error and predictive Brier score when the training and test associations agree, but loses interval coverage and probability accuracy when the association reverses. Deterministic predictive integration provides a way to propagate feature uncertainty through a nonlinear risk model, while its usefulness remains dependent on the fitted completion distribution. The combination of missing-subset scoring, feature-level interval diagnostics and an observed-only reference provides a transparent framework for analyzing missing-modality inference. Extending this framework to clinical data requires independent empirical verification of the dependence and missingness assumptions.

\section*{Declarations}

\textbf{Ethics approval and consent to participate.}
Not applicable. This study uses exclusively synthetic data
and does not involve human or animal participants, patient
records, clinical images, or medical datasets.

\textbf{Consent for publication.}
Not applicable.

\textbf{Data and code availability.}
The reproducibility archive contains the synthetic data
generator, Gaussian copula estimation code, missing-data
simulation procedures, predictive integration algorithms,
numerical results, statistical summaries, and figure
generation scripts. All synthetic data can be regenerated
using the specified simulation parameters and random seeds.
No external datasets are required to reproduce the experiments.

\textbf{Competing interests.}
The authors declare that they have no competing interests.

\textbf{Funding.}
This research received no external funding.


\begin{thebibliography}{99}
\bibitem{baltrusaitis} Baltru\v{s}aitis T, Ahuja C, Morency LP. Multimodal machine learning: A survey and taxonomy. \emph{IEEE TPAMI} 41(2):423--443, 2019. \url{https://doi.org/10.1109/TPAMI.2018.2798607}.
\bibitem{medfuse} Hayat N, Geras KJ, Shamout FE. MedFuse: Multi-modal fusion with clinical time-series data and chest X-ray images. \emph{PMLR} 182:479--503, 2022. \url{https://proceedings.mlr.press/v182/hayat22a.html}.
\bibitem{mimic} Johnson AEW, Pollard TJ, Berkowitz SJ, et al. MIMIC-CXR, a de-identified publicly available database of chest radiographs with free-text reports. \emph{Scientific Data} 6, 317 (2019). \url{https://doi.org/10.1038/s41597-019-0322-0}.
\bibitem{world} Xi S, Hu S, Wang S, et al. A radiographic world model for clinical reasoning and evidence generation. \emph{arXiv preprint} arXiv:2609.07719, 2026. \url{https://arxiv.org/abs/2609.07719}.
\bibitem{cm2} Wu F, Chan TH, Wang F, Yin G, Yu L. Cross-Modal Alignment via Variational Copula Modelling. \emph{ICML}, PMLR 267:67128--67146, 2025. \url{https://proceedings.mlr.press/v267/wu25d.html}.
\bibitem{rubin} Rubin DB. Inference and missing data. \emph{Biometrika} 63(3):581--592, 1976. \url{https://doi.org/10.1093/biomet/63.3.581}.
\bibitem{little} Little RJA. Missing data assumptions. \emph{Annual Review of Statistics and Its Application} 8:89--107, 2021. \url{https://doi.org/10.1146/annurev-statistics-040720-031104}.
\bibitem{grounding} Xi S, Hu S, Wang S, et al. Grounding Radiology Report Findings into Medical Image Segmentation. \emph{npj Digital Medicine} 9, 895 (2026). \url{https://doi.org/10.1038/s41746-026-03051-0}.
\bibitem{sklar} Sklar A. Fonctions de repartition a n dimensions et leurs marges. \emph{Annales de l'ISUP} 8:229--231, 1959.
\bibitem{zhao} Zhao Y, Udell M. Missing Value Imputation for Mixed Data via Gaussian Copula. \emph{KDD}, 2020. \url{https://arxiv.org/abs/1910.12845}.
\bibitem{zhao2} Zhao Y, Udell M. Matrix Completion with Quantified Uncertainty through Low Rank Gaussian Copula. \emph{NeurIPS} 33, 2020. \url{https://papers.nips.cc/paper/2020/hash/f076073b2082f8741a9cd07b789c77a0-Abstract.html}.
\bibitem{guo} Guo C, Pleiss G, Sun Y, Weinberger KQ. On Calibration of Modern Neural Networks. \emph{ICML}, PMLR 70:1321--1330, 2017. \url{https://proceedings.mlr.press/v70/guo17a.html}.
\bibitem{brier} Brier GW. Verification of forecasts expressed in terms of probability. \emph{Monthly Weather Review} 78(1):1--3, 1950.
\bibitem{gneiting} Gneiting T, Raftery AE. Strictly proper scoring rules, prediction, and estimation. \emph{Journal of the American Statistical Association} 102(477):359--378, 2007. \url{https://doi.org/10.1198/016214506000001437}.
\bibitem{ovadia} Ovadia Y, Fertig E, Ren J, et al. Can You Trust Your Model's Uncertainty? Evaluating Predictive Uncertainty Under Dataset Shift. \emph{NeurIPS}, 2019. \url{https://arxiv.org/abs/1906.02530}.
\bibitem{tibshirani} Tibshirani RJ, Barber RF, Cand\`es EJ, Ramdas A. Conformal Prediction Under Covariate Shift. \emph{NeurIPS}, 2019. \url{https://arxiv.org/abs/1904.06019}.
\end{thebibliography}
\end{document}